\pdfoutput=1
\documentclass[sigconf,nonacm]{acmart}

\usepackage{amsmath}

\usepackage[ruled,vlined,linesnumbered]{algorithm2e}

\usepackage{booktabs}
\usepackage{multirow}
\usepackage{makecell}
\usepackage{array}

\usepackage{graphicx}
\usepackage{subcaption}
\usepackage{tikz}
\usetikzlibrary{shapes,arrows.meta,positioning,fit,calc}

\usepackage{listings}
\lstdefinelanguage{json}{
    basicstyle=\ttfamily\footnotesize,
    showstringspaces=false,
    breaklines=true,
    literate=
     *{0}{{{\color{blue}0}}}{1}
      {1}{{{\color{blue}1}}}{1}
      {2}{{{\color{blue}2}}}{1}
      {3}{{{\color{blue}3}}}{1}
      {4}{{{\color{blue}4}}}{1}
      {5}{{{\color{blue}5}}}{1}
      {6}{{{\color{blue}6}}}{1}
      {7}{{{\color{blue}7}}}{1}
      {8}{{{\color{blue}8}}}{1}
      {9}{{{\color{blue}9}}}{1}
      {:}{{{\color{red}{:}}}}{1}
      {,}{{{\color{red}{,}}}}{1}
      {\{}{{{\color{black}{\{}}}}{1}
      {\}}{{{\color{black}{\}}}}}{1}
      {[}{{{\color{black}{[}}}}{1}
      {]}{{{\color{black}{]}}}}{1},
}

\usepackage{xcolor}
\definecolor{codegreen}{rgb}{0,0.6,0}
\definecolor{codegray}{rgb}{0.5,0.5,0.5}
\definecolor{codepurple}{rgb}{0.58,0,0.82}

\usepackage{enumitem}
\setlist{nosep, leftmargin=*}

\usepackage{url}

  \newcommand{\fix}[1]{#1}

\newcommand{\rev}[1]{#1}

\title{TAREEK: An Automated Traffic Simulation Framework for Any U.S.\ Metropolitan Area}

\author{Jalal Khalil}
\affiliation{\institution{St.\ Cloud State University}\city{St.\ Cloud}\state{MN}\country{USA}}
\email{jalal.khalil@stcloudstate.edu}

\author{Arein Duaibes}
\affiliation{\institution{College of Saint Benedict \& Saint John's University}\city{St.\ Joseph}\state{MN}\country{USA}}
\email{aduaibes001@csbsju.edu}

\author{Da Yan}
\affiliation{\institution{Indiana University Bloomington}\city{Bloomington}\state{IN}\country{USA}}
\email{yanda@iu.edu}

\author{Virginia Sisiopiku}
\affiliation{\institution{University of Alabama at Birmingham}\city{Birmingham}\state{AL}\country{USA}}
\email{vsisiopi@uab.edu}

\begin{document}
\renewcommand{\authorsaddresses}{}
\raggedbottom

\begin{abstract}
Deploying agent-based traffic simulations to new regions typically
requires weeks of manual data preparation, proprietary survey data, and
specialized expertise, limiting adoption by planners and researchers.
We present TAREEK (from Arabic \textit{tar\={\i}q}, meaning road or path), an open-source, configuration-driven system designed with two central goals: automation and accuracy.
Given only a set of Federal Information Processing Standards (FIPS) county codes, TAREEK
automatically downloads Census and employment data, discovers and integrates
multimodal transit feeds, generates a synthetic population with activity-based
travel plans, executes the simulation via MATSim, and validates outputs against
national traffic count stations, using only open data and requiring no code changes.
The calibrated baseline can then support what-if studies, such as estimating
the effect of a road closure or a planned transit extension.
We evaluate TAREEK on four U.S.\ metropolitan areas: Birmingham~(AL),
Twin Cities~(MN), Chicago~(IL), and New York~(NY), spanning populations from
0.9 to 12.9~million and transit systems ranging from a single bus operator to multi-agency heavy-subway networks. Results show that the system produces realistic travel demand
with simulated traffic volumes closely matching observed counts across the regions.
Source code and documentation are available at \url{https://github.com/jalal1/Tareek}.
\end{abstract}



\maketitle

\section{Introduction}
\label{sec:introduction}

\textbf{Motivation.}
Transportation planning decisions, from infrastructure investment to congestion pricing to transit network redesign, increasingly depend on simulation models that capture interactions among millions of individual travelers, heterogeneous modes, and spatially distributed land-use patterns~\cite{ortuzar2011modelling}. Agent-based microsimulation, exemplified by MATSim~\cite{horni2016multi}, has emerged as the state of the art because it represents each traveler as an autonomous agent with individual activity schedules, mode preferences, and route choices. \rev{Once a baseline is calibrated, practitioners can run what-if studies by editing the simulation inputs and re-running, for example closing a road or changing a link's speed or capacity in the network and measuring the effect.}

Despite their analytical power, deploying agent-based simulations for a new metropolitan area remains labor-intensive. The central question addressed in this paper is: \emph{Can a configuration-driven pipeline bring an arbitrary U.S.\ metropolitan area from specification to a validated simulation with only light per-region tuning?}

\fix{Answering this question requires addressing five interrelated challenges: \emph{data heterogeneity} across population, commute, geometry, transit, and survey sources, each with its own resolution and schema~\cite{census2020,lodes2023,osm2025,gtfs2023,nhts2022,tbi2023}; \emph{geographic scalability} to any U.S.\ metropolitan area at any agent count, specified by configuration rather than engineering effort; \emph{data sparsity}, since origin--destination travel surveys are unavailable for many regions and demand must be synthesized from national-level sources while remaining faithful to local behavior; \emph{transit network discovery}, because a metropolitan area is typically served by many independent transit agencies whose schedules must be discovered and fused automatically; and \emph{tuning and calibration}, since an agent-based simulation exposes many interacting parameters whose per-region hand-tuning is the dominant barrier to portability~\cite{miller2023current}.}

\textbf{Contributions.}
This paper presents the design, implementation, and empirical validation of TAREEK, a configuration-driven agent-based traffic simulation system designed for deployment to arbitrary U.S.\ metropolitan areas. The principal contributions, addressing the five challenges above in order, are:

\begin{itemize}
  \item \textbf{Unified data fusion across heterogeneous sources.} A single JSON configuration file specifies the study region, data sources, modes, and simulation parameters; the pipeline fuses all required data into a consistent simulation input.

  \item \textbf{Region-agnostic scaling.} The pipeline generates activity plans for study areas ranging from 91K to 1.06M agents on a single workstation, scaling to any U.S.\ metropolitan area without additional engineering effort.

  \item \fix{\textbf{Hybrid synthetic demand generation.} A generator that fuses Census employment data, travel surveys, and OSM POIs via gravity models~\cite{wilson1967statistical,ortuzar2011modelling}, Markov-chain activity sequencing~\cite{arentze2004pattern}, and Kernel Density Estimation (KDE) departure-time models~\cite{silverman1986density}.}

  \item \fix{\textbf{Automatic transit network integration.} The system automatically discovers and fuses public transit schedules overlapping the study region (1 to 45 transit agencies across our experiments) into MATSim-compatible transit networks with no manual selection.}

  \item \fix{\textbf{Data-driven recommender for tuning and calibration.} A recommender that derives an initial calibrated configuration from The American Community Survey (ACS)~\cite{census2020} data and updates demand and mode-scoring parameters after each MATSim run via a clamped log-ratio rule, addressing the dominant deployment barrier in current activity-based platforms~\cite{miller2023current}.}

  \item \fix{\textbf{Multi-area empirical validation.} We validate the system on four U.S.\ metropolitan areas (0.9--12.9~million population) using link-level traffic volumes assessed via GEH, RMSE, and Pearson correlation.}
\end{itemize}

Unlike activity-based platforms such as ActivitySim~\cite{activitysim2024} that depend on pre-computed skim matrices and local behavioral surveys, and unlike pure gravity-model pipelines that lack activity structure, TAREEK combines a lightweight gravity model (for spatial distribution), survey-based Markov chains (for activity structure), and KDE (for temporal variability) into a single pipeline that runs from open data alone.
Our earlier work developed MATSim-based traffic simulations for Birmingham, AL, studying shared micromobility~\cite{khalil2021traffic}, ride-hailing demand and network impacts~\cite{khalil2022realistic,khalil2024urban}, ride-pooling service options~\cite{salman2023ridepooling}, transportation network company effects on congestion~\cite{salman2023tnc}, and public transit ridership~\cite{sultana2022potential}. The earliest work in this line tackled the open-data bootstrapping problem for a single region~\cite{guo2019realistic}. All of those studies were manually configured for a single metropolitan area; the present work generalizes the approach into a configuration-driven framework deployable to any U.S.\ metropolitan area.

\fix{The framework is currently being adopted by the TREND Lab at the University of Alabama at Birmingham (UAB) for an ongoing study, where it replaces the manually crafted MATSim pipelines used in our prior work. Early experience indicates substantial reductions in the human effort required to bootstrap a new study area.}

\section{Related Work}
\label{sec:related_work}

\textbf{POLARIS.}
POLARIS~\cite{auld2016polaris} is an integrated activity-based demand and mesoscopic traffic simulation framework developed at Argonne National Laboratory. Its key strength is tight coupling of demand generation with network assignment, producing internally consistent demand--supply equilibria within a single platform. However, deploying POLARIS to a new metropolitan area requires assembling region-specific networks, calibrating behavioral parameters against local surveys, and manually preparing transit schedules, and its repository is hosted on an internal Argonne GitLab instance, limiting community adoption.

\textbf{ActivitySim.}
ActivitySim~\cite{activitysim2024} is an open-source activity-based demand modeling platform adopted by several U.S.\ Metropolitan Planning Organizations. Its key strength is a rich behavioral model of full-day activity schedules, capturing tour formation, destination choice, and mode choice in a unified framework. However, it produces no simulation output and requires coupling with a separate traffic assignment tool, and geographic portability requires substantial per-region configuration effort.

\textbf{BEAM.}
BEAM~\cite{beam2024report} extends MATSim with within-day mode choice, ride-hail modeling, and energy consumption estimation. Its key strength is fine-grained within-day replanning that captures mode substitution between private vehicles, transit, and ride-hail. However, BEAM lacks built-in population synthesis: users must supply externally generated activity plans (typically from ActivitySim), creating a fragmented two-tool workflow that complicates reproducibility and geographic portability.

\textbf{SimMobility.}
SimMobility~\cite{adnan2016simmobility} couples microscopic driving, mid-term activity scheduling, and long-term land-use dynamics across multiple time scales. Its key strength is cross-scale consistency: decisions made at the land-use level propagate coherently into daily activity patterns and individual vehicle trajectories. It has been deployed primarily in Singapore and Boston; adapting it to a new metropolitan area requires calibration at all three scales, and its non-standard license limits portability.

\textbf{Other recent work.}
Liu et al.~\cite{liu2024melbourne} present an activity-based MATSim model of Melbourne, and Link et al.~\cite{link2023evidence} apply MATSim for policy analysis in a Czech city; both are hand-tuned for a single region. Miller~\cite{miller2023current} notes that despite advances in behavioral realism, the barrier to deploying activity-based models in new regions remains high. Li et al.~\cite{li2024hybrid} highlight the need for standardized validation workflows for multi-modal simulations.

\textbf{Comparison with existing systems.}
\label{sec:system_comparison}
Table~\ref{tab:system_comparison} compares the proposed system with POLARIS~\cite{auld2016polaris}, BEAM~\cite{beam2024report}, SimMobility~\cite{adnan2016simmobility}, and ActivitySim~\cite{activitysim2024}. While each offers mature capabilities in its target domain, all require substantial region-specific setup effort (network assembly, behavioral calibration, externally generated populations or proprietary skim matrices). Our system targets a complementary niche: end-to-end automation from region specification to validated results using exclusively open data, requiring only FIPS county codes in a JSON configuration file.

\begin{table}[h!]
\centering
\caption{Feature comparison of agent-based simulation systems ($\bullet$~supported, $\circ$~partial, ---~not supported).}
\label{tab:system_comparison}
\footnotesize
\resizebox{\columnwidth}{!}{%
\begin{tabular}{@{}l c c c c c@{}}
\toprule
\textbf{Feature} & \textbf{Ours} & \textbf{POLARIS} & \textbf{BEAM} & \textbf{SimMobility} & \textbf{ActivitySim} \\
\midrule
Traffic simulation       & $\bullet$ & $\bullet$ & $\bullet$ & $\bullet$ & ---       \\
Demand generation        & $\bullet$ & $\bullet$ & ---       & $\bullet$ & $\bullet$ \\
Population synthesis     & $\bullet$ & $\bullet$ & ---       & $\circ$   & $\circ$   \\
GTFS transit       & $\bullet$ & $\circ$   & $\bullet$ & $\circ$   & ---       \\
Geographic portability   & $\bullet$ & $\circ$   & $\circ$   & ---       & $\circ$   \\
Web interface      & $\bullet$ & ---       & ---       & ---       & ---       \\
Open-source        & $\bullet$ & $\circ$   & $\bullet$ & $\circ$   & $\bullet$ \\
\bottomrule
\end{tabular}%
}
\end{table}

\section{System Architecture}
\label{sec:architecture}

\begin{figure*}[t]
\centering
\includegraphics[width=\textwidth,keepaspectratio]{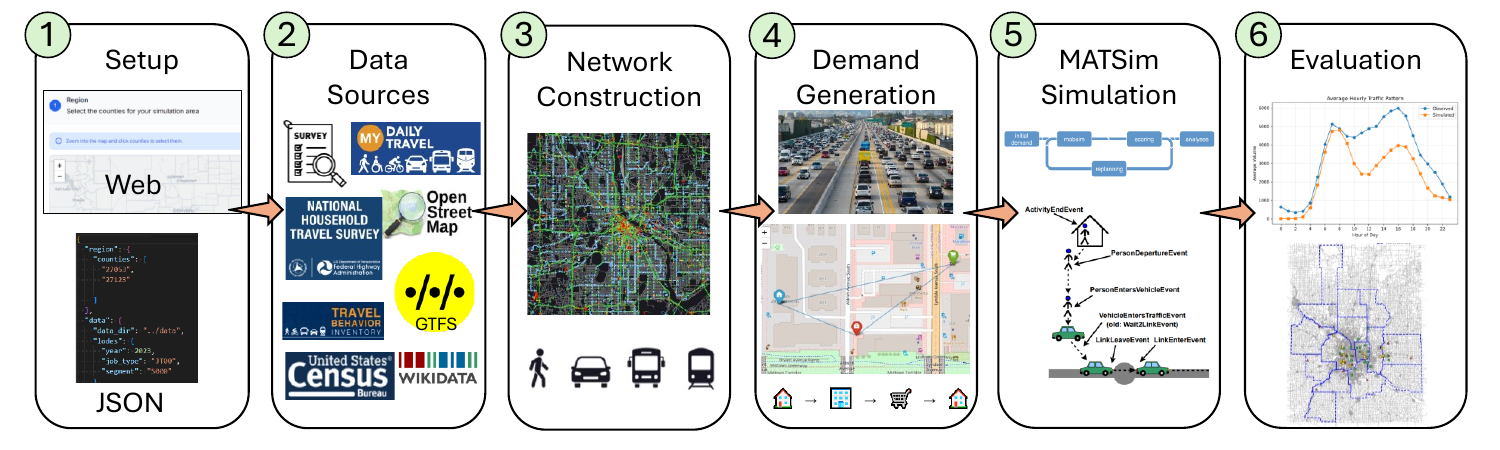}
\Description{Block diagram showing the six-stage TAREEK pipeline: Setup, Data Sources, Network Construction, Demand Generation, MATSim Simulation, and Evaluation, connected by arrows from a user-provided region specification (via web or JSON) through simulation outputs to validation against ground-truth counts.}
\caption{End-to-end TAREEK system architecture.}
\label{fig:architecture}
\end{figure*}

\fix{Figure~\ref{fig:architecture} shows the end-to-end pipeline with the following stages: (1) \emph{Setup}, where the user prepares a JSON configuration file, either by editing it manually or through the web application, and launches the experiment from the command line; (2) \emph{Data Sources}, where required datasets are loaded from the DuckDB~\cite{raasveldt2019duckdb} store if present, and otherwise downloaded and saved to it; (3) \emph{Network Construction}, where the road and transit network is built for the study region; (4) \emph{Demand Generation}, where synthetic travel demand is produced; (5) \emph{MATSim Simulation}, which executes the agent-based traffic simulation~\cite{horni2016multi}; and (6) \emph{Evaluation}, where simulated volumes are compared against ground-truth counts that default to U.S.\ Federal Highway Administration (FHWA)~\cite{fhwa2010traffic} count stations and can be augmented with a user-supplied local counts file.}

\fix{The system supports any U.S.\ metropolitan area by changing the FIPS county codes in the configuration file, with network files cached and reused across experiments sharing the same region. To speed up execution, the demand-generation stage produces work and non-work plans in parallel across worker processes.}

\fix{To make setup easier, instead of editing the configuration file manually, users can use the companion web application Tareek-web (Appendix~\ref{app:webapp}), which produces the JSON configuration file that the command-line pipeline consumes. A natural extension, left as future work, is to run experiments directly from the web application so users can monitor progress and download results from the browser.}

\section{Data Sources}
\label{sec:duckdb}

All data are ingested from open national sources. The 2020 Census~\cite{census2020} provides population counts at the census-block level (the finest spatial unit published by the U.S.\ Census Bureau, typically corresponding to a city block in urban areas) used for population synthesis. The Longitudinal Employer--Household Dynamics Origin--Destination Employment Statistics, henceforth LODES~\cite{lodes2023}, provides block-level home-to-work commute flows for OD matrix construction. OpenStreetMap~\cite{osm2025} supplies the road network and points of interest for destination assignment. Public transit schedules, automatically discovered from the Mobility Database catalog~\cite{mobilitydatabase2025}, provide transit routes and stop locations. The U.S.\ National Household Travel Survey (NHTS)~\cite{nhts2022} is a nationally representative survey of household travel behavior conducted by FHWA; it, together with any available regional travel surveys~\cite{tbi2023}, supplies activity chain templates, mode shares, and departure time distributions. ACS provides county-level commute mode shares used to calibrate transit demand beyond NHTS national averages. FHWA operates a nationwide network of permanent count stations that record hourly vehicle volumes on major roadways, which we use as ground-truth observations for validation.

All ingested data is stored in DuckDB~\cite{raasveldt2019duckdb}, an embedded columnar OLAP database that runs as a single file within the experiment directory, requiring no external database server and enabling full experiment portability.

\section{Demand Generation}
\label{sec:demand_generation}

\begin{figure}[t]
\centering
\includegraphics[width=\columnwidth,keepaspectratio]{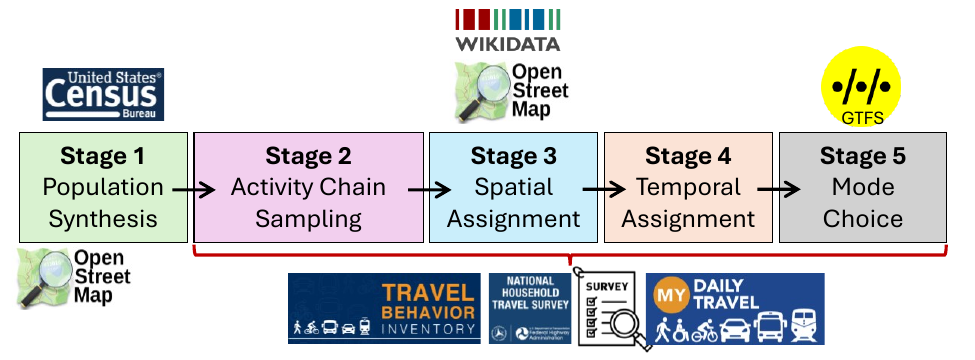}
\Description{Block diagram showing the five-stage demand generation pipeline: Population Synthesis, Activity Chain Sampling, Spatial Assignment, Temporal Assignment, and Mode Choice, each grounded in a different data source.}
\caption{The five-stage demand generation pipeline. Each stage draws on a data source to build a complete daily activity plan for every agent.}
\label{fig:demand}
\end{figure}

\fix{Census products~\cite{lodes2023,census2020} tell us \emph{where} people live and work at block-level resolution but not \emph{how} they travel; household travel surveys~\cite{nhts2022,tbi2023,mydailytravel2019} provide trip purposes, modes, departure times, and activity sequences for a small sample but cannot locate the population at fine spatial resolution. Neither is sufficient on its own for agent-based simulation. We close the gap with a five-stage pipeline (Figure~\ref{fig:demand}) detailed in Sections~\ref{sec:population_synthesis}--\ref{sec:mode_choice}; each stage exposes a number of blending parameters that incorporate local data when available and fall back to national sources (e.g., NHTS) when it is not.}

\fix{Because each plan is built by a sequence of stochastic stages, an individual draw may occasionally produce an invalid intermediate result: the activity chain generation stage may not produce a chain with the required activity type, the spatial assignment stage may not find a candidate destination near the assigned location, and the temporal assignment stage may produce a schedule that does not fit in a 24-hour day. We handle these cases with stage-local retries: each stage has an independent retry budget, set to 10 in our experiments, and a plan is discarded only when all retries at a stage are exhausted. The remaining sections describe each stage and its retry logic in turn. Empirically, the resulting plan-construction success rate exceeds $99\%$ across all four study metros (Table~\ref{tab:overview}), so the fraction of dropped plans is negligible.}

\subsection{Population Synthesis}
\label{sec:population_synthesis}

We derive the synthetic population from two Census products. The decennial Census P1 table~\cite{census2020} provides the total number of residents $P_b$ in each census block $b$, and LODES~\cite{lodes2023} provides $n_{\text{emp},b}$, the number of \emph{employed residents} of block $b$ (i.e., people who live in $b$ regardless of where they work). The number of non-employed residents (retirees, students, unemployed, etc.) is then everyone who lives in the block but is not in the LODES employed count, computed residually as
\begin{equation}
\label{eq:nonemp}
n_{\text{non},b} = \max(0,\; P_b - n_{\text{emp},b}),
\end{equation}
and each block $b$ is geocoded to its centroid.

\textbf{Agent allocation.}
We simulate a configurable fraction $s \in (0, 1]$ of the real population, the \emph{scaling factor}, instead of one agent per resident. A full one-to-one simulation is prohibitively expensive for large metropolitan areas (e.g., New York), so simulating a sample (e.g., $s = 0.1$ for a 10\,\% sample) keeps the experiment tractable on a single workstation while preserving the geographic and demographic distribution of the population. The target number of synthetic agents is $N = s \sum_b P_b$. We allocate agents to blocks using Hamilton's largest-remainder method~\cite{balzer1991algorithms}, which converts the proportional block quotas into integer counts such that the allocated total equals exactly $N$ with no accumulated rounding drift. Each agent's home location is then perturbed by a Gaussian offset from the block centroid ($\sigma \approx 50$\,m): without this jitter, every agent in a block would share identical centroid coordinates, producing pathological clustering at routing time. The value $\sigma = 50$\,m is a heuristic chosen to spread agents across a typical urban block footprint without crossing into neighbors; we have not yet tuned it empirically, and a sensitivity analysis over $\sigma$ is left to future work.

\textbf{Block-group aggregation.}
U.S.\ Census geography is organized hierarchically: a \emph{census block} is the finest unit (typically one city block), and LODES provides commute flows at this block level. A \emph{block group} is the next level up the hierarchy, formed by combining several adjacent census blocks into a single, larger unit; we compute OD matrices at this coarser block-group level. A full block-level OD matrix is prohibitively expensive at metropolitan scale: the Twin Cities contain roughly $50\text{K}$ blocks, requiring multiple $50\text{K} \times 50\text{K}$ matrices exceeding 100\,GB. Aggregating to block groups reduces each matrix to approximately $4\text{K} \times 3\text{K}$ entries (${<}100$\,MB), over three orders of magnitude smaller. We recover fine-grained spatial resolution at plan-generation time in three steps: (i)~the OD matrix tells us which block-group an agent's destination falls in; (ii)~within that block-group, we pick a specific block in proportion to its share of block-group employment; and (iii)~we draw the agent's exact destination coordinates by jittering the chosen block's centroid by the same Gaussian offset described for home locations above.

\subsection{Activity Chain Generation}
\label{sec:activity_chains}

Each agent needs a daily activity chain, an ordered sequence such as Home$\to$Work$\to$Shopping$\to$Home. We model chains as a second-order Markov process over seven activity types: Home, Work, Shopping, School, Dining, Social, and Other. These types are derived by consolidating the NHTS trip-purpose codes~\cite{nhts2022}: we merge Medical/Dental into Other and retain Dining as a separate type from Social/Recreational, yielding seven canonical categories.

\textbf{Transition estimation.}
From survey trip records, we extract per-respondent daily chains and estimate second-order transition probabilities
\begin{equation}
\label{eq:markov}
P(a_t \mid a_{t-2}, a_{t-1}),
\end{equation}
where $a_t$ is the activity type at position $t$ in the chain. Second-order conditioning lets the model distinguish, for example, the activity that follows Home$\to$Work (typically continuing to a Shopping or Dining stop on the way home) from the activity that follows Social$\to$Work (much rarer and likely to return Home). When a particular context $(a_{t-2}, a_{t-1})$ is unobserved in the training data, we fall back to the first-order estimate $P(a_t \mid a_{t-1})$. Start-activity, end-activity, and chain-length distributions are estimated separately from the full survey corpus as empirical categorical distributions (i.e., each category's probability is its observed frequency in the survey, normalized to sum to one).

\textbf{Work and non-work chain separation.}
Survey chains are partitioned into two pools: \emph{work chains}, which contain at least one Work activity, and \emph{non-work chains}, which contain none. Each worker agent is assigned a chain drawn from the work pool, and each non-worker agent a chain drawn from the non-work pool. Work-pool chains are validated to contain between one and $W_{\max}$ Work activities (default $W_{\max} = 2$, allowing split-shift and lunch-at-home patterns); chains violating this bound are resampled. Non-work chains are further filtered by purpose: when generating trips for a specific non-work purpose (e.g., Shopping), the sampler requires the chain to contain at least one activity of that type. This filter is necessary because the Markov model generates chains by sequentially sampling transitions without look-ahead; a generative run seeded as non-work may produce a chain such as Home$\to$Dining$\to$Home that satisfies the non-work constraint but contains no Shopping activity. Rejection sampling is therefore applied: chains that do not include the target purpose are discarded and redrawn, subject to the activity-chain-generation retry budget described in the section opener.

\textbf{Sampling with early stopping.}
The model samples a start activity and iteratively applies the second-order transitions. Chain length is governed by three parameters. A \emph{soft target} $L_{\text{target}}$ is drawn from the empirical chain-length distribution for each agent; a \emph{minimum length} $L_{\min} = 3$ ensures every chain contains the shortest realistic round trip (e.g., Home--Work--Home); and a \emph{hard ceiling} $L_{\max} = \max(L_{\text{target}} + 4,\; 10)$ forcibly terminates chains that the probabilistic mechanism has not yet stopped, preventing runaway sequences in which the Markov transitions cycle indefinitely. The design balances two competing concerns: a hard cap is necessary so that pathological Markov cycles cannot produce unbounded chains, but cutting off too tightly at $L_{\text{target}}$ would systematically remove the right-tail of the empirical chain-length distribution (the long but legitimate chains that drive transit usage and tour complexity). The four-activity buffer above $L_{\text{target}}$ gives the stochastic stopping rule a chance to fire naturally without truncating these tails, and the minimum $L_{\max} \geq 10$ ensures that even when $L_{\text{target}}$ is small (e.g., 3 or 4), the hard ceiling does not collapse onto the target and prevent natural termination. Between $L_{\min}$ and $L_{\max}$, a probabilistic early-stopping check fires after each appended activity:
\begin{equation}
\label{eq:early_stop}
p_{\text{stop}}(k) =
\begin{cases}
\displaystyle p_{\text{end}}(a_k) \cdot \left(\frac{k - L_{\min}}{L_{\text{target}} - L_{\min}}\right)^{\!\gamma} & \text{if } L_{\min} \leq k < L_{\text{target}}, \\[6pt]
p_{\text{end}}(a_k) & \text{if } L_{\text{target}} \leq k < L_{\max}, \\[6pt]
1 & \text{if } k = L_{\max},
\end{cases}
\end{equation}
where $k$ is the current chain length, $a_k$ is the activity just appended, $p_{\text{end}}(a_k)$ is the survey-derived probability that activity type $a_k$ terminates a chain, and $\gamma$ is an exponent controlling how quickly the ramp approaches $p_{\text{end}}$ as $k$ grows (default $\gamma = 2$). Because $p_{\text{end}}$ is activity-specific, activities that frequently end chains in the survey (e.g., Home) trigger stopping more readily than mid-chain activities (e.g., Shopping). As an alternative to this generative procedure, the system also supports \emph{direct pattern replay}, in which an entire observed chain is sampled uniformly at random from the survey corpus; this trades variability for exact fidelity to survey patterns and is useful as a sanity check or when the analyst wants the demand to reproduce the survey structure without smoothing.

\textbf{Multi-source blending.}
When multiple surveys are loaded (e.g., a regional survey such as the Twin Cities Travel Behavior Inventory~\cite{tbi2023} or the Chicago My Daily Travel survey~\cite{mydailytravel2019} alongside the national NHTS~\cite{nhts2022}), the chain model wraps per-source Markov submodels. At sampling time, a source is selected proportionally to its configured weight and a chain is drawn from that source. \fix{For metropolitan areas without a regional survey,} setting the regional weight to zero yields automatic fallback to NHTS-only chains.

\subsection{Spatial Assignment}
\label{sec:od_matrix}

Given a population and a set of activity chains, spatial assignment places each activity at a concrete location. This proceeds in two steps: (i)~a gravity model distributes trips between block-group origins and destinations, and (ii)~for non-work purposes, a POI sampler selects a specific destination POI (e.g., a particular supermarket or restaurant) within the chosen block group. We describe the two steps in turn.

\textbf{Gravity model and OD matrix.}
\label{sec:gravity_model}
We distribute workers from residential block groups $i$ to employment block groups $j$ using the doubly-constrained gravity model~\cite{wilson1967statistical}. Let $T_{ij}$ denote the number of trips from $i$ to $j$:
\begin{equation}
\label{eq:gravity}
T_{ij} = A_i \, O_i \, B_j \, D_j \, f(c_{ij}),
\end{equation}
where $A_i$ and $B_j$ are origin and destination balancing factors, $O_i$ is the number of workers residing in block group $i$, $D_j$ is the number of jobs in block group $j$, $c_{ij}$ is the Euclidean distance between the centroids of $i$ and $j$, and $f(c_{ij}) = c_{ij}^{-\beta}$ is the distance-decay function. The exponent $\beta$ controls how quickly trip probability decreases with distance; higher values produce shorter trips. We use $\beta = 1.5$ as the default for work trips, a value within the standard empirical range for U.S.\ metropolitan commuting reported in the gravity-model literature~\cite{ortuzar2011modelling}, and expose it as a per-experiment parameter. The balancing factors $A_i$ and $B_j$ enforce the row and column constraints
\begin{equation}
\label{eq:ipf_constraints}
\sum_j T_{ij} = O_i, \qquad \sum_i T_{ij} = D_j,
\end{equation}
on the matrix $T_{ij}$: the first constraint says the trips leaving block group $i$ (summed over all destinations $j$) must equal the workers residing there, and the second says the trips arriving at block group $j$ (summed over all origins $i$) must equal the jobs located there; the workers $O_i$ and jobs $D_j$ themselves are taken from LODES~\cite{lodes2023}. The balancing factors are computed via Iterative Proportional Fitting~(IPF): we initialize the matrix with the friction factors $f(c_{ij})$ alone and then alternate between row scaling and column scaling, which implicitly updates $A_i$ and $B_j$, until the maximum relative error falls below a threshold (default $10^{-4}$, at most 50 iterations). Every worker is therefore assigned exactly one commute destination and every job is filled. We refer to the resulting matrix $[T_{ij}]$ as the \emph{gravity matrix}.

\textbf{Non-work trips.}
Non-work purposes (Shopping, School, Social, Dining, Other) use a singly-constrained gravity model~\cite{wilson1967statistical}: unlike work trips, where LODES tells us exactly how many workers each block group attracts, we have no equivalent ground-truth count of how many shopping, dining, or social trips each block group attracts. We therefore enforce only the origin totals (how many trips each block group \emph{generates}). The attractiveness of destination block group $j$ is the count of purpose-relevant POIs aggregated across its constituent census blocks:
\begin{equation}
\label{eq:poi_attraction}
A_j = \sum_{b \in j} n_{\text{POI},b},
\end{equation}
where $n_{\text{POI},b}$ is the number of purpose-relevant POIs in block $b$ (described in the POI discovery paragraph below). The number of trips from origin block group $i$ to destination block group $j$ is then
\begin{equation}
\label{eq:nonwork_gravity}
T_{ij} = O_i \cdot \frac{A_j \, f(c_{ij})}{\displaystyle\sum_{j'} A_{j'} \, f(c_{ij'})},
\end{equation}
where the distance-decay function retains the form $f(c_{ij}) = c_{ij}^{-\beta}$ but uses a larger exponent (default $\beta = 2.0$ for Shopping, Social, Dining, and Other; $\beta = 1.8$ for School) to reflect the shorter distances typical of non-commute travel. IPF enforces only the origin constraint $\sum_j T_{ij} = O_i$, leaving destination totals to emerge from the attractiveness weights and distance decay.

The origin total $O_i$ specifies how many trips of a given non-work purpose are generated in block group $i$, and is computed as the number of non-employed residents in $i$ multiplied by a per-person daily trip-generation rate for that purpose:
\begin{equation}
\label{eq:nonwork_origin}
O_i = n_{\text{non},i} \, r_{\text{eff}},
\qquad r_{\text{eff}} = (1 - w) \, r_{\text{survey}} + w \, r_{\text{config}}.
\end{equation}
Here $n_{\text{non},i}$ is the number of non-employed residents of block group $i$, aggregated from the block-level counts of Equation~\ref{eq:nonemp}. The rate $r_{\text{eff}}$ is the average number of trips of that purpose that one non-employed resident makes per day (e.g., $r_{\text{eff}} = 0.4$ would mean each non-employed resident makes 0.4 Shopping trips per day on average). It is computed as a blend of two sources: $r_{\text{survey}}$, the empirical per-person rate observed in the loaded travel surveys, and $r_{\text{config}}$, an operator-supplied target rate (e.g., from regional travel demand studies). The blend weight $w \in [0,1]$ controls how much to trust the operator value over the survey: $w = 0$ uses the survey alone, $w = 1$ uses the operator value alone, and intermediate values mix them. Each non-work purpose has its own $(r_{\text{survey}}, r_{\text{config}}, w)$ triple. The recommender described in Section~\ref{sec:recommender} can estimate $r_{\text{config}}$ and $w$ automatically from regional benchmarks, and the resulting values can be accepted, modified, or overridden by the user in the configuration file. Appendix~\ref{app:nonwork_example} walks through a concrete numerical example of this non-work gravity computation.

\textbf{POI discovery and selection.}
\label{sec:poi}
Points of interest are fetched from OpenStreetMap~\cite{osm2025}. Because OSM is community-edited, the county-identifying metadata is not filled in uniformly across the U.S., so we try three strategies in order and stop at the first that succeeds for a given county: (1)~match by FIPS code; (2)~match by Wikidata administrative tag~\cite{wikidata2025}; (3)~query by bounding box and discard POIs falling outside the county boundary. The retrieved POIs are then categorized into activity types via a curated mapping of OSM tags (e.g., restaurants and cafes map to Dining; supermarkets and shops to Shopping), and each POI is assigned to its nearest census block using a kd-tree. To pick a specific POI inside the destination block group, we score each candidate $p$ with an importance weight built from its OSM metadata fields (name, brand, and amenity/shop type):
\begin{equation}
\label{eq:poi_weight}
\pi(p) = \omega_{\text{name}}(p) \cdot \omega_{\text{brand}}(p) \cdot \omega_{\text{type}}(p).
\end{equation}
$\omega_{\text{name}}$ up-weights POIs carrying a name tag over anonymous map features (default $1.5$ vs.\ $1.0$). $\omega_{\text{brand}}$ applies higher weights to recognized chains (e.g., $\omega_{\text{brand}}(\text{Walmart}) = 3.0$ for Shopping vs.\ $1.0$ for an unbranded Shopping POI). $\omega_{\text{type}}$ differentiates facility subtypes via the OSM amenity or shop tag (e.g., $\omega_{\text{type}}(\text{supermarket}) = 2.5$ vs.\ $1.0$ for convenience). These defaults are hand-picked heuristics, not calibrated against empirical attractor data, and are exposed in the configuration file for per-purpose tuning. The weights are normalized to a probability distribution and the destination is drawn by weighted categorical sampling. In sparsely mapped areas where no candidate POI lies near the assigned coordinates, the search radius is expanded gradually (starting at 2\,km and growing by 1\,km on each retry) until a POI is found or the retry budget is exhausted.

\subsection{Temporal Assignment}
\label{sec:temporal_assignment}

We model departure times and activity durations using one-dimensional Gaussian KDE~\cite{silverman1986density} fitted to survey trip records. KDE yields a smooth, continuous density from discrete survey observations, allowing us to sample realistic synthetic times that follow the empirical distribution without being restricted to the observed values. We do not compute inter-activity travel times in this stage; MATSim later routes each leg on the network and computes the actual travel time during simulation.

\textbf{Departure times.}
For each (origin purpose, destination purpose) pair observed in the survey, for example, (Home, Work) or (Work, Shopping), we fit a separate KDE over departure times, expressed as minutes since midnight with domain $[0, 1440]$. When a particular purpose pair has too few observations to produce a reliable estimate, we fall back to a global model that aggregates departure times across all purpose pairs, so that every agent receives a departure time even for rare trip types. Sampled times are clamped to this domain. Each trip's departure time is sampled independently from its own KDE; consistency between consecutive trips (e.g., not departing for the next activity before the previous one ended) is enforced not at sampling time but by the duration model and the feasibility check described below.

\textbf{Activity durations.}
For each activity type, we extract durations from consecutive survey trips as
\begin{equation}
\label{eq:duration_def}
d = t^{d}_{k+1} - t^{a}_{k},
\end{equation}
where $t^{a}_{k}$ is the arrival time at activity $k$ and $t^{d}_{k+1}$ is the departure time of the next trip. Duration depends strongly on time-of-day (work activities that begin in the morning tend to last a full workday, while those beginning in the afternoon tend to be shorter), so we partition durations into four arrival-time bins (morning 0--10\,h, midday 10--14\,h, afternoon 14--18\,h, evening 18--24\,h) and fit a separate KDE per (activity type, time bin) pair. Bins with too few observations fall back to the unbinned KDE for that activity, which aggregates durations across all times of day.

Duration samples can be blended with an operator-supplied target distribution:
\begin{equation}
\label{eq:duration_blend}
d_{\text{blended}} = (1 - w) \, d_{\text{survey}} + w \, d_{\text{target}},
\end{equation}
where $d_{\text{survey}}$ is drawn from the fitted KDE, $d_{\text{target}}$ is drawn from a Gaussian with operator-set mean and standard deviation (e.g., $\mu = 8$\,h, $\sigma = 1$\,h for full-day Work activities), and $w$ is a blend weight. Blending lets practitioners nudge durations toward known targets while preserving the shape of the empirical distribution. Samples violating per-activity duration bounds are rejected and redrawn. Each activity type has a configured minimum and maximum duration that rule out unrealistic samples (e.g., a Work duration is constrained to lie between 10 minutes and 10 hours; a Shopping duration between 5 minutes and 5 hours).

\textbf{Feasibility enforcement.}
Each daily plan must fit within a 24-hour day and end with the agent back home. Because departure times and activity durations are sampled independently, the total occasionally exceeds 1440 minutes; for example, a sampled Home$\to$Work$\to$Shopping$\to$Home chain might draw a 9:00\,AM departure, an 8-hour Work, and a 90-minute Shopping that together push the return home past midnight. We resolve overflows by trimming discretionary activities first (Shopping, Dining, Social, Other) and mandatory ones (Work, School) only if the discretionary tier cannot absorb the surplus. A small random jitter is then applied to the trimmed durations to prevent agents from clustering at identical departure times. If trimming still cannot satisfy the constraints, the temporal-assignment retry budget described in the section opener applies.

\subsection{Mode Choice}
\label{sec:mode_choice}

We assign transportation modes using a survey-based sampling approach that respects geographic and transit-access availability constraints.

\textbf{Base rates.}
Mode shares are computed from the loaded survey data separately for each trip purpose. When multiple survey sources are loaded (e.g., a national and a regional survey), we first combine their per-purpose mode shares into a single survey-derived rate $r_{\text{survey}}$ via a weighted average across sources, with weights set in the configuration. We then optionally blend $r_{\text{survey}}$ with an operator-supplied target $r_{\text{config}}$ to obtain the final mode share for that mode:
\begin{equation}
\label{eq:mode_blend}
r_{\text{final}} = (1 - w) \, r_{\text{survey}} + w \, r_{\text{config}},
\end{equation}
where $w \in [0, 1]$ controls how much weight the operator's target gets relative to the survey. The target $r_{\text{config}}$ can be set manually or estimated automatically by the recommender (Section~\ref{sec:recommender}), which derives it for bus and rail from the public-transit column of ACS table B08301, allowing the generated plans to reflect regional transit usage rather than relying solely on the national survey rates. An optional per-mode share-adjustment term lets practitioners add a fixed offset to individual mode probabilities, useful for sensitivity studies (e.g., probing the network response to a hypothetical 5\,\% increase in transit share).

\textbf{Availability filtering and chain consistency.}
Before sampling, each candidate mode is filtered by an availability check: \emph{car} is always available; \emph{walk} requires the Haversine origin--destination distance to be within a threshold (default 2\,km); \emph{bus} and \emph{rail} require transit stops within an access buffer of both the origin and destination (defaults 800\,m and 1200\,m respectively), answered by R-tree indices over GTFS stops (Section~\ref{sec:transit_integration}). We apply this check to \emph{every} leg of the activity chain and keep only modes eligible on all legs, which enforces the physical constraint that an agent who drives to work cannot switch to transit for the return trip without first returning home by car. The surviving probabilities are rescaled to sum to one and one mode is sampled for the entire chain by a single multinomial draw. If no mode passes on every leg (e.g., a rural origin with no nearby transit and a trip distance exceeding the walk threshold), the fallback mode (car by default) is assigned for the whole chain.

\textbf{Per-subtour mode variation in MATSim.}
The single-mode initial assignment is intentionally coarse: it provides a feasible starting point, and MATSim's iterative replanning then introduces per-subtour mode variation as the simulation runs. Between iterations, the SubtourModeChoice strategy~\cite{horni2016multi} picks a fraction of agents, finds the closed subtours in each selected agent's plan (any contiguous sub-sequence that starts and ends at the same location, e.g., Work$\to$Lunch$\to$Work nested inside the full Home$\to$Work$\to$Lunch$\to$Work$\to$Home tour), and re-assigns the mode of one randomly chosen subtour to a randomly chosen mode from $\{$car, pt, walk$\}$. Over many iterations, the agents who score better with the new modes retain their changes and the population gradually converges to a mode mix that the network can actually carry. 

\section{Network Construction}
\label{sec:transit_integration}

\fix{\textbf{Road network from OpenStreetMap.}
The road network is built from OpenStreetMap~\cite{osm2025}. Given the study region's FIPS county codes, the pipeline downloads the surrounding state-level extracts, clips them to the union of county boundaries, and caches the resulting regional file for reuse across experiments sharing the same region. The clipped data are then converted into a MATSim-compatible road network: coordinates are projected into the region's UTM zone, and each link is tagged with its allowed modes, free-flow speed, capacity, and number of lanes inferred from OSM highway types. A final cleaning pass removes isolated nodes and prunes any link components disconnected from the main road network, ensuring every origin can reach every destination by car.}

\fix{\textbf{Public transit integration.}
When transit modes are enabled, the pipeline additionally fuses public transit schedules into the road network. MATSim requires transit schedules in a custom XML format, whereas transit agencies publish data in GTFS; we automate the discovery, download, conversion, and validation of these feeds with no manual selection. The system queries the Mobility Database~\cite{mobilitydatabase2025} catalog of worldwide GTFS feeds, intersects each feed's bounding box with the study region's envelope of county boundaries, and loads the matching feeds (discarding out-of-region stops during ingestion). Discovered feeds are downloaded, cached locally (re-downloaded after 30 days by default), and ingested into the DuckDB store~\cite{raasveldt2019duckdb}; if no feed matches, the pipeline logs a warning and continues without transit. A separate R-tree~\cite{leutenegger1997str} index is built per transit mode and these indices answer the mode-availability buffer queries of Section~\ref{sec:mode_choice}.}

\fix{\textbf{Feed conversion and merging.}
The core GTFS-to-MATSim conversion is performed by pt2matsim~\cite{pt2matsim2025}; our contribution is the automation layer around it. Each feed is filtered to the region bounding box and to the route types enabled in \texttt{config.json}, then converted via the standard pt2matsim pipeline. When multiple feeds are loaded, all stop and line identifiers are prefixed with the feed's unique ID before merging to prevent silent overwrites across agencies, since different feeds can reuse the same identifiers.}

\fix{\textbf{Post-processing and validation.}
Raw pt2matsim output can contain structural defects that cause MATSim to abort at initialization; we observed such failures on all four experimental metros before adding this pass. The defects arise because pt2matsim's stop-to-link mapping resolves each stop to its nearest road link independently, without a global consistency check, so mapped stops may form invalid (non-walkable) link sequences. The pipeline applies three checks: (i)~\emph{Dead-end stop nodes} (one-directional connector to a stop with no return link) are repaired by adding a mirrored return link; (ii)~\emph{Broken routes} are removed. A route is broken either when its sequence of road links does not form a continuous path (a vehicle cannot travel through it), or, for bus routes specifically, when its first or last stop sits on a piece of network with no connecting road and the bus therefore cannot drive between consecutive trips of the day; in both cases MATSim crashes at runtime; and (iii)~\emph{Orphan stops}: stops that no surviving route uses are pruned. They typically appear after check (ii) removes the only routes that referenced them, and if left behind MATSim's transit router fails when it queries them. The output is the three files MATSim requires: \texttt{network.xml}, \texttt{transitSchedule.xml}, and \texttt{transitVehicles.xml}.}

\section{Recommender for Tuning and Calibration}
\label{sec:recommender}

A configuration-driven pipeline still requires region-specific values for many settings whose effects are coupled. Increasing the maximum walking distance to a transit stop, for example, makes more agents eligible for transit, which shifts demand off the road, which alters congestion, which in turn changes the relative attractiveness of every other mode. Setting such knobs jointly by inspection, region after region, demands deep MATSim expertise and has long been the dominant barrier to deploying activity-based simulations across regions~\cite{horni2016multi,miller2023current}. We address this issue with a recommender that reads regional open data together with the outputs of any previous experiment run for the same region, and writes back a calibrated configuration, annotating every changed value with the observation that justified it so the user can accept, modify, or override individual recommendations.

\fix{\textbf{Two sides.}} The recommender has two sides, invoked together by a single command. The \emph{demand side} tunes the plan-generation settings that determine how many trips each agent makes, which mode they prefer, and how generously transit is treated as available. Its goal is to push the \emph{generated} mode shares and trip rates toward regional benchmarks before the simulation even starts. The \emph{mode-scoring side} tunes the MATSim utility parameters and transit-router settings that determine how attractive each mode is \emph{inside} the simulation. Its goal is to bring the \emph{simulated} mode shares at the end of a MATSim run toward the same regional targets. \fix{Two ground-truth sources anchor every adjustment: ACS table B08301~\cite{census2020} for county-level commute mode shares, and household travel surveys~\cite{nhts2022,tbi2023,mydailytravel2019} for trips-per-person-per-day and average activity-chain length. Trips-per-person-per-day is the average number of trips a typical resident makes in a 24-hour day (e.g., a Home$\to$Work$\to$Shop$\to$Home tour counts as three trips); we read it directly from the survey trip records pooled across all respondents in the region.}

\fix{\textbf{Cold start vs.\ feedback.}} The recommender runs in two modes. \emph{Cold start} is used before any simulation exists for the region. The recommender reads ACS commute shares and survey benchmarks, then picks starting values from a lookup table indexed by the region's transit commute share from ACS (e.g., regions with $>$20\,\% transit commuting get higher transit-trip generation rates and larger walking buffers to transit stops than regions below 5\,\%, since dense transit areas warrant more aggressive transit assignment and longer walking catchments). The pipeline lands within reach of the regional targets on the first MATSim run rather than starting from MATSim's national-average defaults. \emph{Feedback} mode runs after a MATSim experiment completes: it compares the simulated mode share at the final iteration against the ACS commute share for each mode, and updates the relevant mode-utility constants by a clamped log-ratio rule:
\begin{equation}
\label{eq:logratio}
\Delta = \mathrm{clip}\!\left(g \, \ln\frac{r_{\text{target}}}{r_{\text{sim}}},\; -\delta,\; +\delta\right),
\end{equation}
where $r_{\text{target}}$ is the regional Census target share for the mode, $r_{\text{sim}}$ is the share the just-completed simulation produced, and $\Delta$ is added to the corresponding mode-utility constant. The logarithmic form is the standard discrete-choice update that maps a multiplicative gap between target and simulated shares onto an additive correction in utility~\cite{ortuzar2011modelling}. The gain $g \in (0,1]$ controls how aggressively each step closes the gap, and the cap $\delta$ prevents one outlier iteration from pushing a constant by more than $\delta$ utils. We use $g = 0.5$ and $\delta = 1.0$\,util, which typically closes the gap to the regional target within two to four feedback passes (each pass being one full MATSim simulation run followed by one update of the utility constants), without destabilising the equilibrium.

\fix{\textbf{Output.}} Each adjustment is written to a calibrated configuration file alongside the region's input, with an inline comment recording the observation that produced it (e.g., ``regional bus commute share is 2.7\,\%''). The next experiment for the region is then launched against this calibrated file directly; if it does not exist, the pipeline falls back to the default values shipped with the codebase. The per-region configurations used in the evaluation that follows were produced exactly this way: one cold-start invocation followed by two to four feedback passes, each pass being one full MATSim simulation run plus one recommender update.

\section{Evaluation}
\label{sec:evaluation}

\begin{table*}[t]
\centering
\caption{Overview and computational performance of the simulated metropolitan areas.} 
\label{tab:overview}
\footnotesize
\begin{tabular}{@{}l l r r r r r r r r r r@{}}
\toprule
\textbf{Metro Area} & \makecell[r]{\textbf{Network}\\\textbf{Nodes, Edges}} & \textbf{Counties} & \makecell[r]{\textbf{Total}\\\textbf{Population}} & \makecell[r]{\textbf{Work}\\\textbf{Plans (\%)}} & \makecell[r]{\textbf{Non-work}\\\textbf{Plans (\%)}} & \makecell[r]{\textbf{Agents}\\\textbf{(10\%)}} & \makecell[r]{\textbf{Success}\\\textbf{Rate (\%)}} & \makecell[r]{\textbf{Avg.}\\\textbf{Trips}} & \makecell[r]{\textbf{Plan Gen.}\\\textbf{Time (min)}} & \makecell[r]{\textbf{Sim.}\\\textbf{Time (min)}} & \makecell[r]{\textbf{Total}\\\textbf{Time (min)}} \\
\midrule
Birmingham, AL & 89.6K / 204.0K & 2 & 893,851 & 53.1\% & 46.9\% & 90,870 & 99.98\% & 2.76 & 6.9 & 9.6 & 20.2 \\
Twin Cities, MN & 275.2K / 634.9K & 15 & 3,689,612 & 60.8\% & 39.2\% & 312,196 & 99.98\% & 2.72 & 11.9 & 55.0 & 74.9 \\
Chicago, IL & 267.3K / 639.7K & 3 & 6,921,456 & 55.8\% & 44.2\% & 629,292 & 99.98\% & 2.75 & 19.5 & 113.2 & 139.8 \\
New York, NY & 316.6K / 742.6K & 10 & 12,946,426 & 53.5\% & 46.5\% & 1,062,584 & 99.98\% & 2.67 & 39.6 & 333.0 & 382.3 \\
\bottomrule
\end{tabular}
\end{table*}

\subsection{Experimental Design}
\label{sec:experimental_design}

\textbf{Study areas.}
\label{sec:study_areas}
We evaluate the system on four U.S.\ metropolitan areas that span a range of
geographic settings, population scales, and transit complexity: Birmingham, AL;
Twin Cities, MN; Chicago, IL; and New York, NY.
Birmingham is included as a mid-size metropolitan area and is configured as the two-county Jefferson + Shelby region (${\sim}0.9$M population, 91K agents at the 10\% scaling factor) that exercises the pipeline on hardware no larger than a personal workstation. New York (1.06M agents), by contrast, exercises the pipeline on a multi-county region with one of the densest transit networks in the country. Throughout this paper, population counts refer to the union of the configured FIPS counties (Table~\ref{tab:overview}), not to the municipal boundary of the city the region is named after. The New York configuration spans the five boroughs and Westchester (NY) together with four adjacent New Jersey counties (Bergen, Hudson, Essex, Union), since a large share of the daily commute crosses the Hudson River; restricting the study area to the New York side alone would systematically under-represent the regional travel market.
Table~\ref{tab:overview} summarizes the network size, population, synthetic
demand, and computational cost for each area.
The goal of the evaluation is to demonstrate that the automated pipeline can produce a realistic, calibratable baseline from open data alone; we do not claim calibrated accuracy, as that requires iterative refinement by domain practitioners.

\textbf{Experimental configuration.}
\label{sec:exp_config}
All four experiments share a common set of base parameters: gravity-model OD matrices with NHTS-based activity chains (no local survey data), three modes (car, public transit, and walk), FHWA count stations for validation, and 10 MATSim iterations using the Hermes engine~\cite{graur2021hermes}.
We use 10 iterations as a deliberately short run: the goal is to show that the automated pipeline can produce a usable \fix{baseline} from open data with only a small simulation budget, and as the results below show, even at 10 iterations the system already yields realistic mode shares and traffic volumes on all four study areas. Closing the residual gap to ground truth is the job of the calibration loop in Section~\ref{sec:recommender}, which we leave to the practitioner.
All experiments run on Jetstream2~\cite{hancock2021jetstream2,boerner2023access} provisioned with 32 CPU threads, 125\,GB RAM, and Ubuntu Linux, enabling direct comparison of the framework's behavior across regions under consistent infrastructure.
The number of threads and available memory are user-configurable in the \texttt{config.json} file; larger metropolitan areas require more threads and memory to complete within practical time limits.
We apply a 10\% population scaling factor, a well-established practice in the MATSim community~\cite{horni2016multi} that reduces computation time by simulating one in ten agents while preserving aggregate traffic patterns.
Together with the scaling factor, we set matching flow capacity and storage capacity factors of $0.10$ and $0.12$, respectively, following standard MATSim practice~\cite{horni2016multi}: \emph{flow capacity} governs how many vehicles per hour a road link can discharge, and \emph{storage capacity} governs how many vehicles can simultaneously occupy a link.

\textbf{Region-specific transit calibration.}
The NHTS reports a national transit share of ${\sim}3$--5\%, which structurally underestimates transit usage in high-transit metropolitan areas such as New York, where ACS commute data report shares of 20\%--40\%~\cite{census2020}. To bridge this gap, the pipeline supports per-region calibration of bus and rail mode-choice parameters; for example, the New York configuration sets target bus and rail shares of 20\% and 18\% with a 0.7 blend weight toward the config target. Birmingham, by contrast, uses NHTS as-is because its transit ridership is close to the national average. The per-region parameters used here were suggested by the recommender (Section~\ref{sec:recommender}), and the full configuration files are included in the code repository.

\subsection{Experimental Results}
\label{sec:results}

\begin{table}[t]
\centering
\caption{Overall mode share (\%) of generated plans vs. MATSim simulation (final iteration) for each metropolitan area. Walk = active travel (walk only).}
\label{tab:modeshare}
\footnotesize
\resizebox{\columnwidth}{!}{%
\begin{tabular}{@{}l r rrr rrr@{}}
\toprule
  &  & \multicolumn{3}{c}{\textbf{Generated Plans}} & \multicolumn{3}{c}{\textbf{Simulation}} \\
\cmidrule(lr){3-5} \cmidrule(lr){6-8}
\textbf{Metro Area} & \textbf{GTFS} & \textbf{Car} & \textbf{PT} & \textbf{Walk} & \textbf{Car} & \textbf{PT} & \textbf{Walk} \\
\midrule
Birmingham, AL & 1 & 92.11\% & 0.31\% & 7.59\% & 93.04\% & 0.17\% & 6.80\% \\
Twin Cities, MN & 4 & 89.69\% & 1.98\% & 8.31\% & 90.48\% & 1.29\% & 8.23\% \\
Chicago, IL & 6 & 83.59\% & 8.07\% & 8.34\% & 84.66\% & 5.84\% & 9.50\% \\
New York, NY & 45 & 73.21\% & 17.39\% & 9.41\% & 70.55\% & 14.09\% & 15.37\% \\
\bottomrule
\end{tabular}%
}
\end{table}

\textbf{System performance.}
\label{sec:performance}
Table~\ref{tab:overview} presents the computational performance across all four
metropolitan areas. The reported population corresponds to the FIPS counties
included in each experiment. The plan generation success rate is 99.98\%
across all four study areas; the small residual corresponds to agents whose
plan construction exhausted the retry budget during chain, POI, or time
sampling (Section~\ref{sec:demand_generation}).

Two phases dominate total runtime: plan generation and MATSim simulation.
Plan generation scales with agent count, ranging from
${\sim}7$~minutes for Birmingham to
${\sim}40$~minutes for New York.
Simulation time, the primary bottleneck under our 10-iteration budget,
ranges from ${\sim}10$~minutes (Birmingham) to ${\sim}333$~minutes (New York), scaling
with both agent count and network complexity.

\begin{figure*}[tb]
  \centering
  \begin{subfigure}[t]{0.24\textwidth}
    \includegraphics[width=\linewidth]{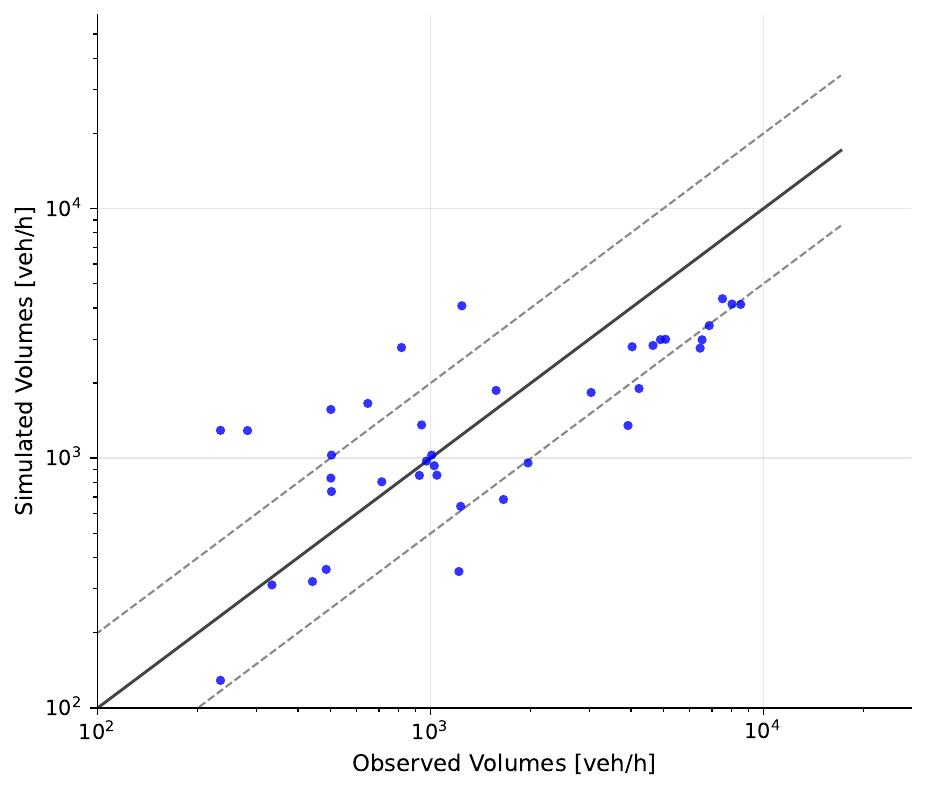}
    \caption{Birmingham, AL}
    \label{fig:counts_birmingham}
  \end{subfigure}
  \hfill
  \begin{subfigure}[t]{0.24\textwidth}
    \includegraphics[width=\linewidth]{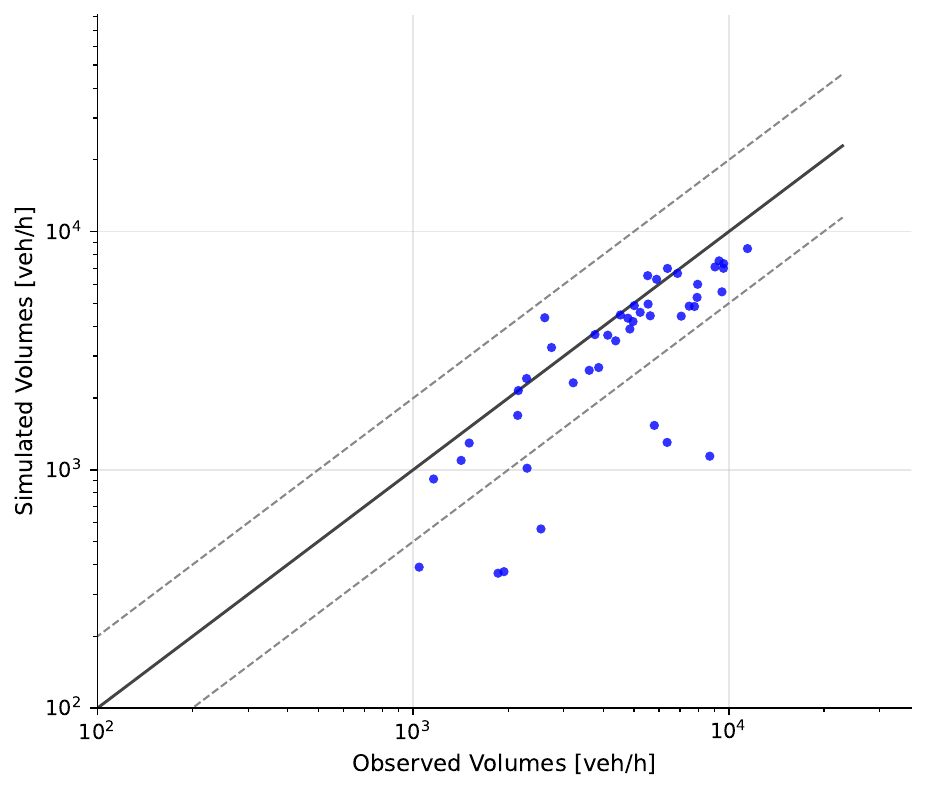}
    \caption{Twin Cities, MN}
    \label{fig:counts_twincities}
  \end{subfigure}
  \hfill
  \begin{subfigure}[t]{0.24\textwidth}
    \includegraphics[width=\linewidth]{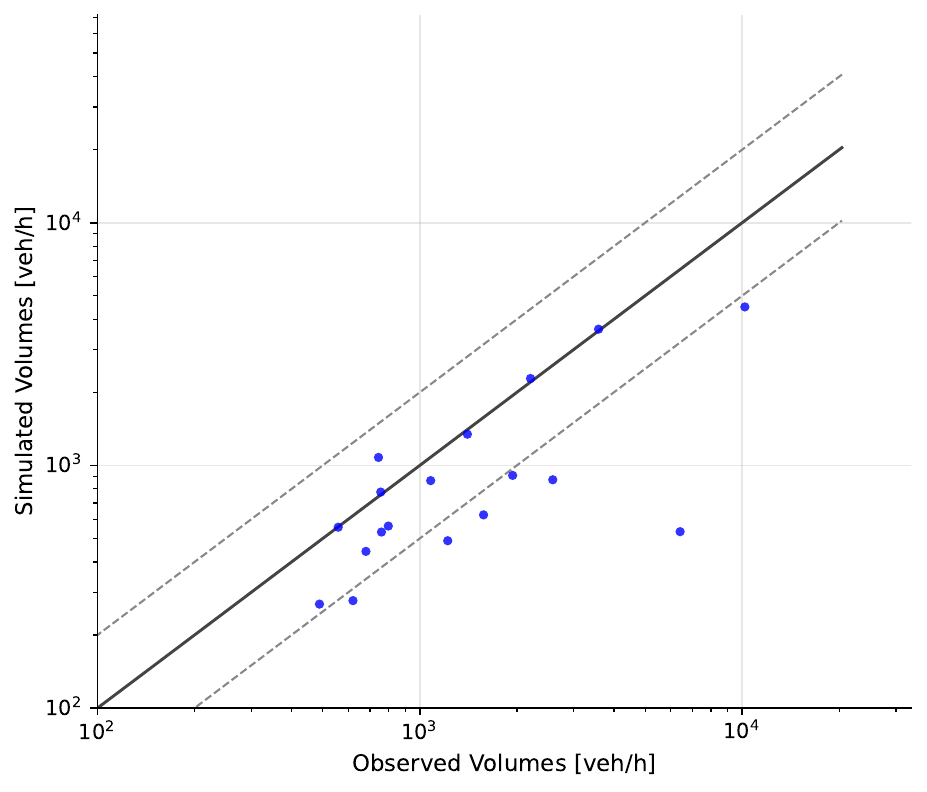}
    \caption{Chicago, IL}
    \label{fig:counts_chicago}
  \end{subfigure}
  \hfill
  \begin{subfigure}[t]{0.24\textwidth}
    \includegraphics[width=\linewidth]{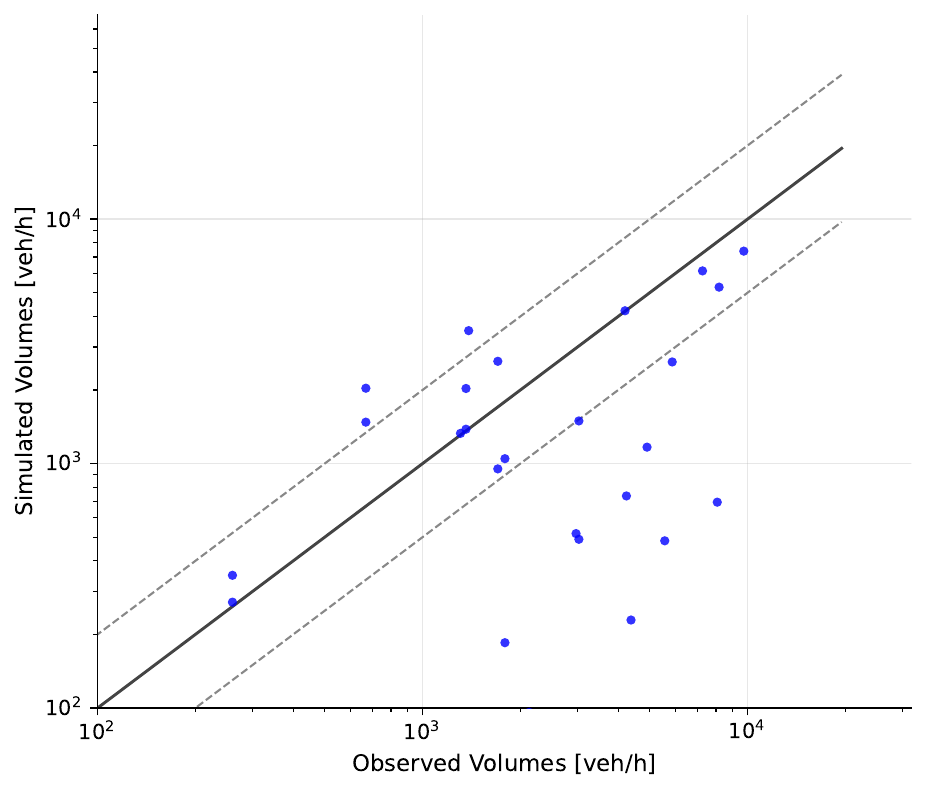}
    \caption{New York, NY}
    \label{fig:counts_newyork}
  \end{subfigure}
  \Description{Four log-log scatter plots comparing simulated versus observed hourly traffic volumes for Birmingham, Twin Cities, Chicago, and New York during the morning peak hour (7--8\,AM). Most points cluster near the diagonal perfect-agreement line, within the half-to-double count envelope.}
  \caption{Simulated vs.\ observed hourly traffic volumes (veh/h) across the four study areas during the morning peak (7--8\,AM). Diagonal line: perfect agreement; flanking lines: 0.5$\times$ and 2.0$\times$ boundaries.}
  \label{fig:counts_cmp}
\end{figure*}

\textbf{Mode share analysis.}
\label{sec:modeshare_analysis}
Table~\ref{tab:modeshare} compares the mode share of the initially generated
plans against the MATSim simulation output for each metropolitan area. The number of GTFS feeds fused into each network ranges from 1 in Birmingham to 45 in New York (e.g., MTA and NJ TRANSIT).
The simulation column reports the mode share at the end of the simulation and is compared against the generated-demand column to show how the shares shift once agents re-plan under congestion.

\fix{Two patterns stand out across the four metropolitan areas. First, public transit share contracts modestly from its generated level in every region, and New York retains the highest simulated PT share by a wide margin, reflecting the region-specific calibration of Section~\ref{sec:exp_config}. Second, car share is broadly stable between the generated plans and the simulated equilibrium, indicating that the open-data demand does not collapse under congestion at the 10-iteration budget. New York is the notable exception: car share drops and walk share rises sharply (from 9.4\% to 15.4\%), consistent with congestion in dense Manhattan-area links pushing some short car trips onto walk under the three-mode (car/PT/walk) configuration used here.}

\textbf{Traffic volume validation.}
\label{sec:volume_validation}
To validate the synthetic demand against real-world traffic observations, we
compare simulated hourly volumes with ground-truth counts from FHWA
count stations. Figure~\ref{fig:counts_cmp} presents scatter plots of
observed versus simulated volumes (veh/h) for all four metropolitan areas on
log-log axes during the morning peak hour (7--8\,AM).

Across all four metropolitan areas, the majority of count stations fall within the 0.5$\times$ to 2.0$\times$ envelope, indicating that the synthetic population already reproduces aggregate traffic patterns at a useful level of approximation for subsequent calibration. A residual gap on selected corridors is expected: high-volume highways often carry freight and long-distance flows that a person-trip model does not represent. Adding a freight layer~\cite{matsim_freight} is a natural model extension and is left to future work.

\begin{figure}[tb]
\includegraphics[width=\columnwidth]{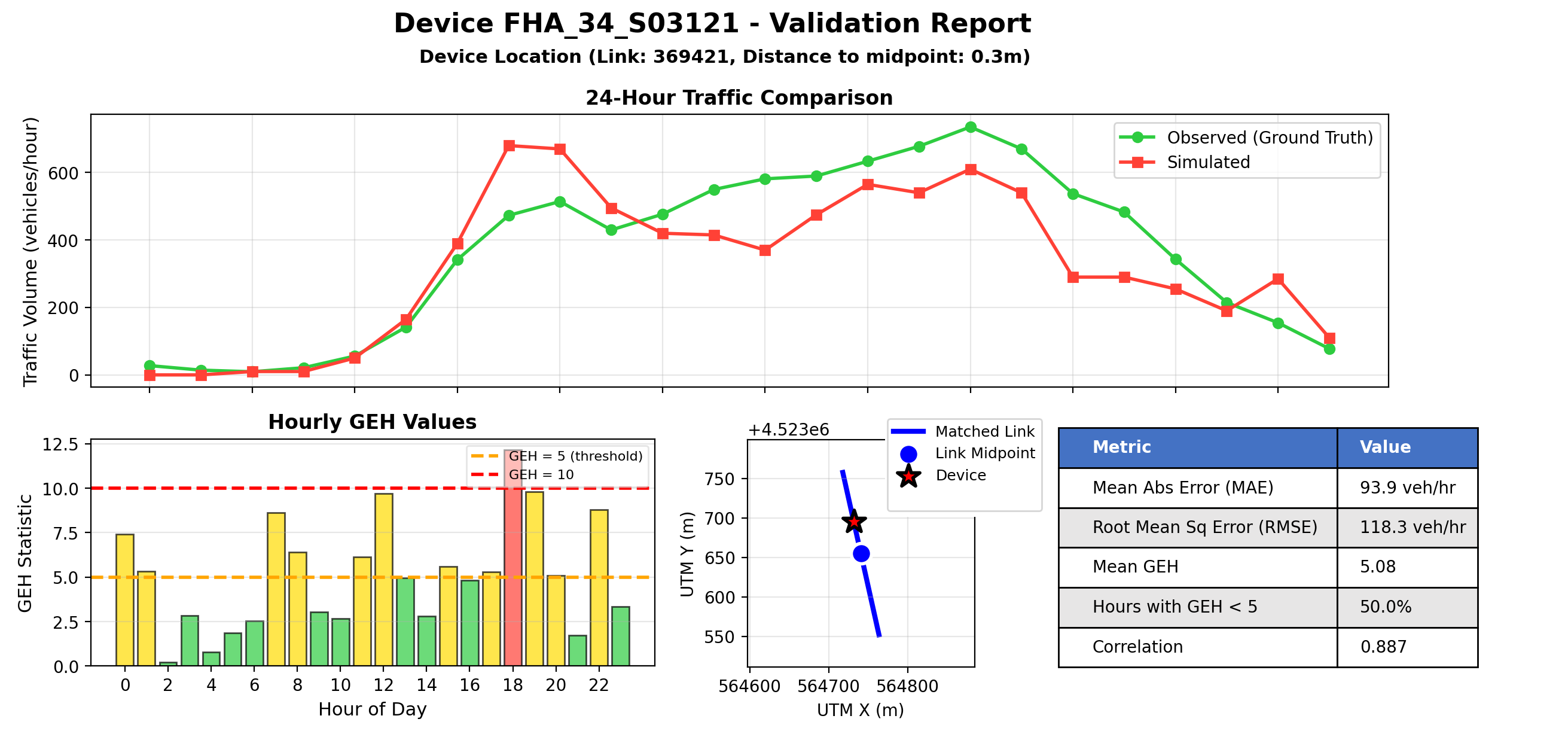}
\Description{Per-station validation report showing a 24-hour bar chart of simulated versus observed volumes, hourly GEH values, a map excerpt of the station location, and a summary statistics table.}
\caption{Example per-station validation report for one FHWA count station. The title identifier (e.g., \texttt{FHA\_34\_S03121}) encodes the data source (FHWA), the state FIPS code (34 = New Jersey), and the station identifier within that state.}
\label{fig:station_report}
\end{figure}

The system also generates a per-station validation report for every count station. Figure~\ref{fig:station_report} shows an example with three components: (1)~a spatial panel confirming the matched network link and station location; (2)~a 24-hour observed-vs.-simulated volume plot revealing the temporal profile including peak periods; and (3)~an hourly GEH bar chart (thresholds at 5 and 10) with a summary of MAE, RMSE, mean GEH, \%~hours with GEH\,$<$\,5, and Pearson correlation. These reports let practitioners localize errors to plausible sources, such as the synthetic demand (e.g., a low simulated volume during a specific hour may trace back to a skewed survey-derived distribution of departure times, activity durations, or another temporal input) or modes that the current pipeline does not yet generate (e.g., ride-hailing or shared mobility, planned for future work). In addition to these per-station reports, we have developed Tareek-Vis (Appendix~\ref{app:simvis}), an interactive desktop application that replays MATSim outputs on the road and transit network, highlighting congested links and active transit vehicles in real time.

\textbf{When local survey data matter.}
\label{sec:survey_effect}
NHTS~\cite{nhts2022} is a reasonable national default but averages travel behavior across all geographies, missing region-specific patterns in chain lengths, short-trip mode shares, and departure times. The pipeline therefore supports loading a regional survey alongside NHTS and blending the two at a configurable weight (Section~\ref{sec:demand_generation}). Table~\ref{tab:survey_comparison} validates a 70\%~TBI / 30\%~NHTS blend against TBI-only and NHTS-only runs on six Twin Cities count stations. We selected stations inside the urban core with moderate observed volumes (roughly 650--2{,}800\,veh/h), excluding stations on the study-area edge where boundary effects dominate, freight-heavy freeway segments that the person-trip pipeline does not model, and very-low-volume stations where GEH becomes numerically unstable. GEH$<$5 is the standard pass threshold in transportation practice for an individual hourly observation. Across these six stations the blend achieves the lowest AM-peak GEH in every case (driving GEH below~1 at three stations) and matches or exceeds the better single survey on the share of hours within the GEH$<$5 threshold at four of six. This confirms that regional and national surveys are complementary rather than redundant, and that the blending mechanism is the recommended configuration when a regional survey is available.

\begin{table}[t]
\centering
\caption{Per-station validation for Twin Cities: TBI-only, NHTS-only, and a 70\% TBI / 30\% NHTS blend. Lower Peak GEH and higher \%~hours GEH$<$5 are better; bold marks the best value per row.}
\label{tab:survey_comparison}
\footnotesize
\resizebox{\columnwidth}{!}{%
\begin{tabular}{@{}l rrr rrr@{}}
\toprule
 & \multicolumn{3}{c}{\textbf{Peak GEH (7--8\,AM)}} & \multicolumn{3}{c}{\textbf{\% hours GEH$<$5}} \\
\cmidrule(lr){2-4} \cmidrule(lr){5-7}
\textbf{Station} & \textbf{TBI} & \textbf{NHTS} & \textbf{Blend} & \textbf{TBI} & \textbf{NHTS} & \textbf{Blend} \\
\midrule
10338 & 13.0 & 3.2 & \textbf{0.3} & 8 & \textbf{33} & 21 \\
11517 & 20.7 & 10.0 & \textbf{0.6} & 0 & 12 & \textbf{17} \\
10206 & 12.1 & 19.1 & \textbf{0.9} & 4 & 4 & \textbf{12} \\
10730 & 6.8 & 12.4 & \textbf{3.5} & 21 & 4 & 21 \\
11196 & 5.2 & 8.2 & \textbf{3.7} & \textbf{29} & 17 & 25 \\
00420 & 6.5 & 15.2 & \textbf{2.9} & 0 & 12 & \textbf{17} \\
\bottomrule
\end{tabular}%
}
\end{table}

\section{Conclusion and Future Work}
\label{sec:conclusion}

We presented an open-source, configuration-driven system that automates the full pipeline from region specification to validated agent-based traffic simulation. Validated across four U.S.\ metropolitan areas of varying size and transit complexity, the system produces reasonable mode shares and traffic volume estimates from a single JSON configuration file, without manual network coding, proprietary data, or external preprocessing tools. The framework is currently being adopted by the TREND Lab at UAB for an ongoing research, where early experience indicates substantial reductions in the effort required to stand up a new study area compared to the manually crafted MATSim pipelines used in our prior Birmingham, AL studies~\cite{guo2019realistic,khalil2021traffic,khalil2022realistic,khalil2024urban}.

First, we plan to extend geographic coverage beyond the U.S.\ by integrating international data sources such as Eurostat~\cite{eurostat2021geostat}, UK Census~\cite{ons2021census}, and regional GTFS repositories~\cite{opendata_oepnv_delfi,transport_data_gouv_fr,mobilitydatabase2025}, enabling deployment to European and other global metropolitan areas with minimal changes to the pipeline. Second, we plan to incorporate AI agents that autonomously calibrate travel demand parameters in a closed-loop simulation cycle, moving toward a self-calibrating framework that minimizes manual intervention and adapts to diverse urban contexts.

\begin{acks}
This work used Jetstream2 at Indiana University through allocation CIS240724 from the Advanced Cyberinfrastructure Coordination Ecosystem: Services \& Support (ACCESS) program, which is supported by National Science Foundation grants \#2138259, \#2138286, \#2138307, \#2137603, and \#2138296.

We acknowledge the use of generative AI, in particular Anthropic's Claude, as a coding and writing assistant during the development of the TAREEK codebase and the preparation of this manuscript. All technical design decisions, experimental results, and final text were reviewed and validated by the authors.
\end{acks}

\bibliographystyle{ACM-Reference-Format}
\bibliography{references}

\clearpage
\appendix

\section{Tareek-web: Web Application for Configuration}
\label{app:webapp}

\begin{figure}[!htbp]
\centering
\includegraphics[width=\columnwidth,keepaspectratio]{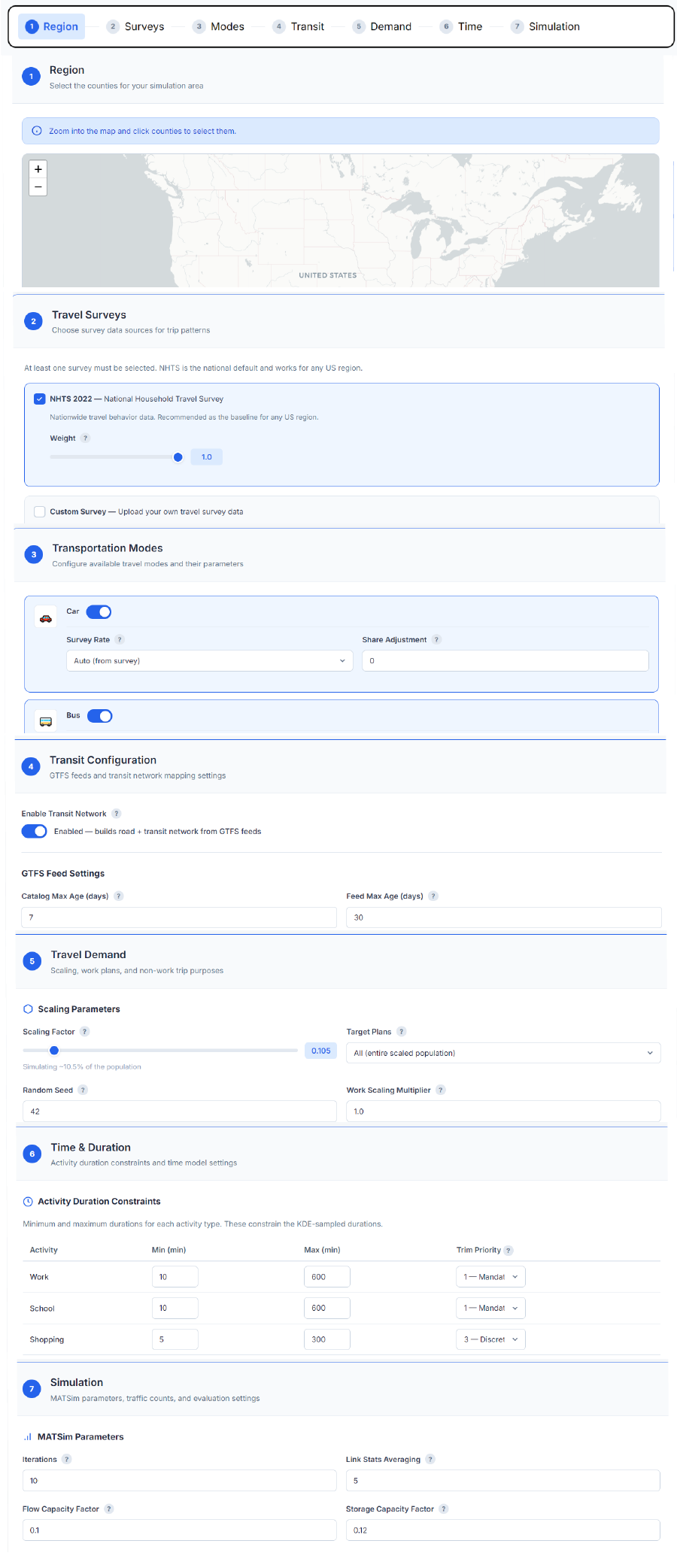}
\Description{Composite screenshot of the Tareek-web application showing the seven configuration stages stacked vertically: Region (with an interactive U.S.\ map), Travel Surveys, Transportation Modes, Transit Configuration, Travel Demand, Time \& Duration, and Simulation.}
\caption{Tareek-web application: the seven configuration stages.}
\label{fig:web_interface}
\end{figure}

Tareek-web guides the user through seven configuration stages (region, surveys, modes, transit, demand, time, and simulation) validating each input as it is entered before exporting the JSON configuration file. The experiment itself is still launched from the command line. Figure~\ref{fig:web_interface} shows representative screenshots across several stages. A demo video covering the full workflow is available at \url{https://www.youtube.com/watch?v=Vlc4IO8HXN4}.

\section{Worked Example: Non-work Gravity Model}
\label{app:nonwork_example}

\begin{figure}[!htbp]
\centering
\includegraphics[width=\columnwidth,keepaspectratio]{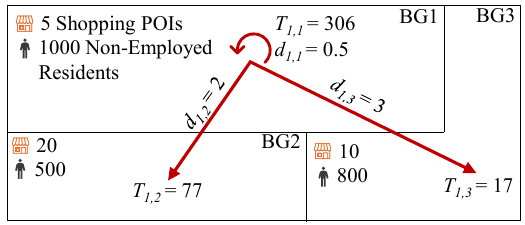}
\Description{Three adjacent block groups (BG1 top-left, BG2 bottom-left, BG3 bottom-right) annotated with their non-employed resident counts and Shopping POI counts; red arrows from BG1 show the resulting Shopping trip flows, with a self-loop $T_{1,1}=306$, an arrow to BG2 labeled $T_{1,2}=77$, and an arrow to BG3 labeled $T_{1,3}=17$.}
\caption{An example of the non-work gravity model for the Shopping purpose: each block group is annotated with its Shopping POI count and non-employed resident count, and the red arrows from BG1 show the resulting Shopping-trip distribution.}
\label{fig:nonwork_example}
\end{figure}

To make the non-work gravity computation of Section~\ref{sec:od_matrix} concrete, consider three neighbouring block groups for the Shopping purpose with $\beta = 2$ and $r_{\text{eff}} = 0.4$. Suppose block group 1 (BG1) has $n_{\text{non},1} = 1000$ non-employed residents and $A_1 = 5$ Shopping POIs; BG2 has $n_{\text{non},2} = 500$ and $A_2 = 20$; BG3 has $n_{\text{non},3} = 800$ and $A_3 = 10$. The distances (in km) from BG1's centroid to BGs 1, 2, 3 are 0.5, 2, and 3 (the model uses centroid-to-centroid distance, and for the intra-zonal term $c_{ii}$ (where the origin and destination centroids coincide) a small positive value is used in place of zero so that $c^{-\beta}$ remains finite). The origin total for BG1 is $O_1 = 1000 \times 0.4 = 400$ Shopping trips/day. The attractiveness-times-decay weights $A_j \, c_{1j}^{-2}$ are $5 \times 4 = 20$ for $j{=}1$, $20 \times 0.25 = 5$ for $j{=}2$, and $10 \times 0.111 \approx 1.1$ for $j{=}3$, summing to $26.1$. Applying Equation~\ref{eq:nonwork_gravity}: $T_{1,1} \approx 400 \times 20/26.1 \approx 306$, $T_{1,2} \approx 400 \times 5/26.1 \approx 77$, $T_{1,3} \approx 400 \times 1.1/26.1 \approx 17$, summing to exactly $O_1 = 400$. Most of BG1's Shopping trips stay within BG1 despite BG2 having four times as many POIs, because the strong distance penalty ($\beta = 2$) outweighs the attractiveness advantage at 2\,km. Both the decay exponent $\beta$ and the per-purpose POI weights are exposed as user-configurable parameters, so analysts can soften the distance penalty or re-weight attractiveness terms to match local travel behaviour. Figure~\ref{fig:nonwork_example} visualizes the three block groups and the resulting Shopping-trip flows from BG1.

\section{Tareek-Vis: Simulation Visualizer}
\label{app:simvis}

\begin{figure}[!htbp]
\centering
\includegraphics[width=\columnwidth,keepaspectratio]{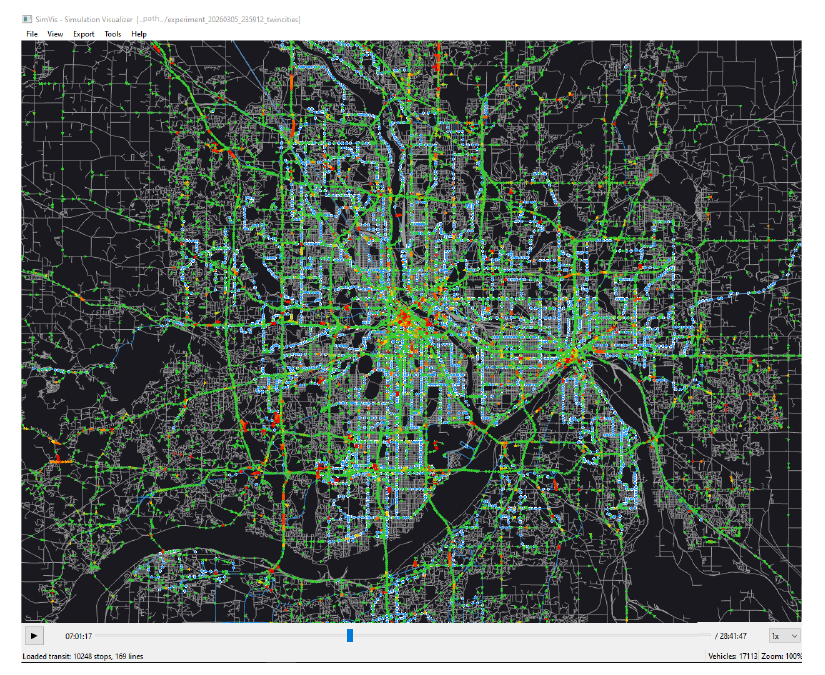}
\Description{Screenshot of the SimVis simulation visualizer showing a Twin Cities MATSim simulation at the morning peak hour. The road network is rendered on a black background with green and red colouring on links indicating free-flow and congested traffic respectively; blue dots and arcs show transit stops and lines; a time slider sits at the bottom of the window.}
\caption{Tareek-Vis replaying a Twin Cities MATSim experiment at the morning peak. Green links carry free-flow traffic; red links are congested; blue elements are transit stops and lines.}
\label{fig:simvis}
\end{figure}

To help practitioners interpret simulation outputs, we developed Tareek-Vis, an interactive desktop application that replays MATSim experiment outputs from TAREEK on the underlying road and transit network. Tareek-Vis loads the simulated vehicle trajectories together with the GTFS-derived transit network and renders, for any selected timestamp, the moving vehicles, transit lines, stop locations, and per-link congestion (colour-coded green to red, where red marks links operating near capacity). A time slider lets the user step forward and backward through the full simulation day, expose peak-hour bottlenecks, and inspect agent flows on individual corridors. Figure~\ref{fig:simvis} shows a Twin Cities example during the morning peak; the downtown Minneapolis core and several radial arteries appear in red, while transit lines are visible in blue. Tareek-Vis is not yet publicly released but is planned for open-source distribution alongside a future TAREEK release.

\end{document}